\documentclass[journal]{IEEEtran}
\usepackage{cite}
\usepackage{graphicx}
\usepackage{amsmath}
\usepackage{pdfpages}
\usepackage{url}
\usepackage{xcolor}

\begin{document}

\title{A Gate-Driven Multistage Op-amp for Low Power Biomedical Instrumentation in 180 nm CMOS

}
\author{
    \IEEEauthorblockN{Raihan Khan Akash}\\
    \IEEEauthorblockA{
        Department of Electrical and Computer Engineering\\
        The University of Alabama in Huntsville\\
        Huntsville, AL, USA\\
        Email: raihan.khan@uah.edu
    }
}

\maketitle

\begin{abstract}
This work presents the design and simulation of a gate-driven multistage operational amplifier (op-amp) in 180 nm CMOS for low-power biomedical instrumentation. The amplifier employs a three-stage architecture consisting of an NMOS differential input pair with a PMOS active load, a PMOS common-source gain stage with Miller compensation, and a push-pull output stage incorporating resistive body-biasing networks. A behavioral macromodel is also developed for system-level simulations. The circuit is evaluated in LTspice using 180 nm predictive technology models (PTMs). At 27$^\circ$C with a capacitive load of 200 pF, the amplifier achieves an open-loop DC gain of 98.4 dB, a phase margin of 69.2$^\circ$, and a common-mode rejection ratio of 96.8 dB. The open-loop $-3$ dB bandwidth, unity-gain bandwidth, and slew rate are 0.124 Hz, 10.5 kHz, and 2.11 V/$\mu$s, respectively. The power drawn from the positive supply is 0.59 mW under a dual supply voltage of $\pm$1.8 V. The simulated input-referred noise is 1.84, 2.60, and 5.78 $\mu$V$_{\mathrm{rms}}$ over the EEG, ECG, and EMG frequency bands considered in this study, respectively. Temperature-dependent simulations at $-27^\circ$C, 0$^\circ$C, and 27$^\circ$C are performed to evaluate variations in circuit performance. Compared with selected previously reported designs, the amplifier achieves higher DC gain at the expense of bandwidth and power efficiency. These simulation results indicate its potential for low-frequency biomedical signal acquisition.

\end{abstract}


\section{INTRODUCTION}

Operational amplifiers (op-amps) are widely used in biomedical instrumentation for the amplification and conditioning of low-amplitude physiological signals. Biopotential signals, including electrocardiogram (ECG), electroencephalogram (EEG), and electromyogram (EMG), require analog front-end circuits with low input-referred noise, adequate common-mode rejection, and high input impedance \cite{Harrison2003,Yazicioglu2007}. The development of CMOS integrated circuits has enabled increasingly compact biomedical acquisition systems for wearable monitoring and neural recording \cite{VanHelleputte2023}. Recent developments have also demonstrated the integration of configurable gain and bandwidth settings within multichannel acquisition systems to accommodate different types of biopotential signals \cite{Fath2024}.

Several circuit design techniques have been investigated to address the trade-off between noise and power consumption in biomedical amplifiers. Wattanapanitch et al. investigated energy-efficient differential amplifier architectures for neural recording, while Denison et al. employed chopper stabilization to reduce low-frequency noise during the acquisition of neural field potentials \cite{Wattanapanitch2007,Denison2007}. The integration of chopper-stabilized instrumentation amplifiers into low-power EEG acquisition systems has also been explored \cite{Verma2010}. Furthermore, amplifier architectures with improved input impedance and dynamic range have been developed to reduce the influence of electrode offsets and interference during neural recording \cite{Chandrakumar2017}.

The voltage gain of a single-stage CMOS amplifier is primarily limited by the transconductance and output resistance of its constituent transistors. Cascading multiple amplification stages can increase the overall DC gain, although the additional poles introduce stability concerns that require appropriate frequency compensation \cite{Leung2001}. Aminzadeh et al. investigated frequency compensation techniques for three-stage amplifiers operating over a wide range of capacitive loads \cite{Aminzadeh2022}. More recently, Gupta et al. examined the use of reversed nested Miller compensation, flipped voltage followers, and slew-rate enhancement circuits to improve the frequency and transient responses of three-stage amplifiers in 180 nm CMOS technology \cite{Gupta2024}.

Several approaches have also been investigated to improve the performance of CMOS operational transconductance amplifiers (OTAs) under low-voltage and low-power conditions. Bulk-driven architectures allow operation at supply voltages comparable to or below the transistor threshold voltage \cite{1,3}. However, the lower bulk transconductance relative to gate transconductance can limit voltage gain and bandwidth unless additional circuit techniques are employed \cite{Ballo2022}. Multistage architectures and enhanced gain techniques have been investigated to address these limitations \cite{2,Kulej2020HighGain}. The selection of an appropriate topology therefore depends on the relative importance of voltage gain, bandwidth, power consumption, and output driving capability for the intended application.

In this work, a gate-driven three-stage operational amplifier is designed and evaluated using 180 nm CMOS predictive technology models (PTMs). The architecture consists of an NMOS differential input stage with a PMOS active load, a PMOS common-source gain stage, and a push-pull output stage. Miller compensation with a series resistor is employed to improve frequency stability, while resistive body-biasing networks are incorporated into the output stage. Unlike designs targeting ultra-low supply voltages, the present work focuses on achieving high DC gain and capacitive load driving capability using dual supply voltages of $\pm$1.8 V.

The amplifier performance is investigated through transistor-level simulations in LTspice, considering voltage gain, frequency response, phase margin, input and output resistances, common-mode rejection ratio, slew rate, and input-referred noise. The effects of temperature and load capacitance are also examined. A behavioral macromodel is developed for system-level simulations, and the obtained performance is compared with previously reported CMOS amplifier designs to assess the design trade-offs relevant to low-frequency biomedical instrumentation.

\section{CIRCUIT DESIGN AND ARCHITECTURE}

\begin{figure*}[!t]
\centering
\includegraphics[width=0.95\textwidth]{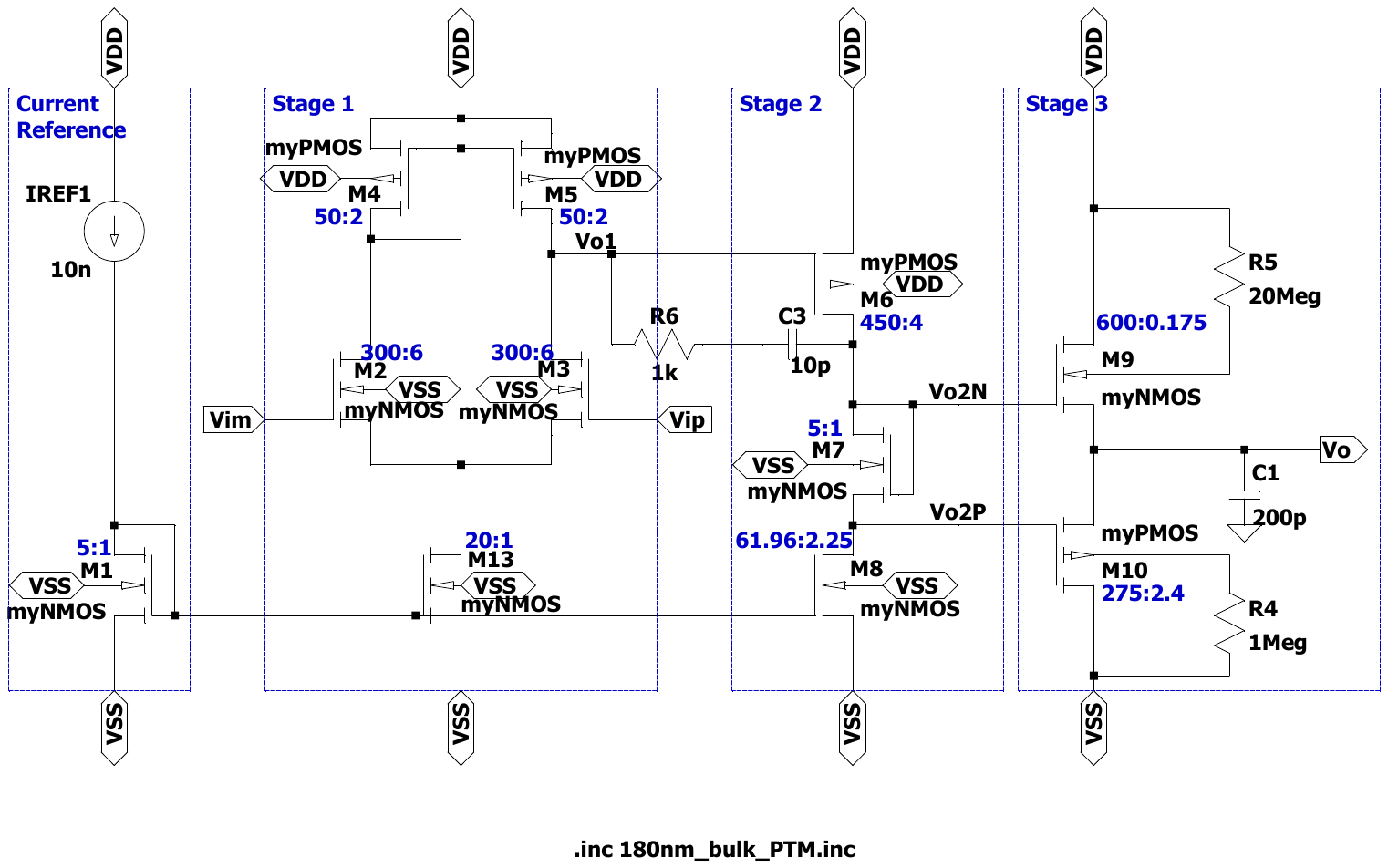}
\caption{Circuit schematic of the three-stage CMOS operational amplifier with transistor dimensions and passive component values.}
\label{fig:schematic}
\end{figure*}

The amplifier employs a three-stage topology consisting of a differential input stage, a common-source gain stage, and a push-pull output stage. The first two stages provide voltage amplification, while the third stage provides current drive to the load. The complete circuit schematic is shown in Fig.~\ref{fig:schematic}, and the transistor dimensions and passive component values are summarized in Table~\ref{tab:final_design}. The circuit operates from dual supply voltages of $\pm$1.8 V.

\subsection{Differential Input Stage}

The first stage consists of an NMOS differential pair ($M_2$ and $M_3$) with a PMOS current-mirror active load ($M_4$ and $M_5$). The differential pair converts the input voltage difference into a current difference, which is subsequently converted into a single-ended voltage at node $V_{o1}$. This configuration provides voltage amplification and common-mode rejection at the input stage \cite{Razavi2017}.

The bias current is established by the NMOS current mirror formed by $M_1$ and $M_{13}$. A reference current of 10 nA and a nominal current-mirror ratio of 1:4 are employed to limit the current consumption of the input stage. The differential pair and active-load transistors are sized with relatively long channel lengths to increase their output resistance, thereby contributing to the voltage gain of the stage. At low bias currents, the relationship between drain current and transconductance depends on the inversion region of the MOS transistor. Device models covering weak, moderate, and strong inversion, together with transconductance-to-current ratio methodologies, provide a general framework for selecting transistor dimensions and bias currents in low-power analog circuits \cite{Enz1995,Silveira1996}. Furthermore, transistor dimensions influence device matching, which is an important consideration in differential amplifier design because mismatch can contribute to input offset voltage \cite{Pelgrom1989}.

\subsection{Common-Source Gain Stage and Frequency Compensation}

The second stage employs a PMOS common-source transistor ($M_6$) with an NMOS current-source transistor ($M_8$). Transistor $M_7$ is configured as a diode-connected NMOS device between nodes $V_{o2N}$ and $V_{o2P}$, establishing the voltage difference required to drive the output-stage transistors.

Cascading amplification stages introduces additional poles into the frequency response, which may reduce the phase margin of the amplifier. Different Miller compensation techniques have been investigated to control pole locations and improve the stability of multistage amplifiers. Series nulling resistors can also be employed to modify undesirable zeros introduced by the compensation network \cite{Palumbo2002}. The performance of single-Miller compensation techniques depends on the relationship among stage transconductance, load capacitance, bandwidth, and phase margin \cite{Grasso2022SMC}.

In the present design, the compensation network consists of a 10 pF capacitor ($C_3$) and a 1 k$\Omega$ series resistor ($R_6$) connected between nodes $V_{o1}$ and $V_{o2N}$. The series resistor is included to modify the compensation zero and improve the frequency response of the amplifier.
The dimensions of $M_6$ and $M_8$ are selected through circuit simulation, considering the voltage gain, bias current, and available voltage headroom.

\subsection{Push-Pull Output Stage}

The third stage consists of an NMOS transistor ($M_9$) and a PMOS transistor ($M_{10}$) arranged in a complementary source-follower configuration. The output voltage is obtained from the common source node of the two transistors. This arrangement allows the output stage to source and sink current while providing a lower output resistance than the preceding gain stages. The use of dedicated output buffers allows the current driving function to be separated from the voltage amplification stages. Alternative buffer architectures, including class-AB circuits based on flipped voltage followers, have been investigated to improve the transient response when driving large capacitive loads \cite{Torralba2002}. In the present architecture, the output driving function is provided by the complementary NMOS and PMOS source-follower transistors.

The bulk terminals of $M_9$ and $M_{10}$ are connected through resistors $R_5$ and $R_4$ to the positive and negative supply rails, respectively. These resistive body-biasing networks are incorporated into the output stage to investigate its output resistance and voltage swing characteristics.

A capacitive load of 200 pF is connected to the output for the nominal performance evaluation. Additional load-capacitance values are considered during transient analysis to examine their effects on the slew rate of the amplifier.

\subsection{Transistor Sizing and Component Values}

The transistor dimensions and passive component values used in the final circuit are presented in Table~\ref{tab:final_design}. The selected dimensions reflect the design trade-offs among voltage gain, power consumption, frequency response, and output driving capability.

\begin{table}[!t]
\centering
\caption{Transistor Dimensions and Component Values}
\label{tab:final_design}
\begin{tabular}{|c|c|c|l|}
\hline
\textbf{Component} &
\textbf{W ($\mu$m)} &
\textbf{L ($\mu$m)} &
\textbf{Function} \\
\hline
$M_1$ & 5 & 1 & Reference mirror \\
\hline
$M_{13}$ & 20 & 1 & Tail current source \\
\hline
$M_2$, $M_3$ & 300 & 6 & Differential pair \\
\hline
$M_4$, $M_5$ & 50 & 2 & Active load \\
\hline
$M_6$ & 450 & 4 & Gain transistor \\
\hline
$M_7$ & 5 & 1 & Level shifting \\
\hline
$M_8$ & 61.96 & 2.25 & Current source \\
\hline
$M_9$ & 600 & 0.175 & NMOS pull-up \\
\hline
$M_{10}$ & 275 & 2.4 & PMOS pull-down \\
\hline
\multicolumn{4}{|c|}{\textbf{Passive Components and Bias}} \\
\hline
$C_3$ & \multicolumn{3}{|c|}{10 pF (Miller compensation)} \\
\hline
$R_4$ & \multicolumn{3}{|c|}{1 M$\Omega$ (PMOS body bias)} \\
\hline
$R_5$ & \multicolumn{3}{|c|}{20 M$\Omega$ (NMOS body bias)} \\
\hline
$R_6$ & \multicolumn{3}{|c|}{1 k$\Omega$ (Series compensation)} \\
\hline
$C_1$ & \multicolumn{3}{|c|}{200 pF (Load capacitance)} \\
\hline
$I_{\mathrm{REF}}$ & \multicolumn{3}{|c|}{10 nA (Reference current)} \\
\hline
\end{tabular}
\end{table}

\section{SIMULATION METHODOLOGY}

The amplifier is evaluated in LTspice using 180 nm bulk CMOS predictive technology models (PTMs) \cite{PTM180}. DC operating point, AC, DC transfer function, transient, and noise analyses are performed to characterize the circuit. Unless otherwise specified, the nominal simulations are conducted at 27$^\circ$C with a capacitive load of 200 pF.

\subsection{Frequency Response and Stability}

The open-loop frequency response is obtained through AC analysis using a differential input excitation with a small-signal magnitude of 1 V. The DC gain, open-loop $-3$ dB bandwidth, and unity-gain bandwidth (UGB) are extracted from the resulting magnitude response.

The unity-gain frequency, $f_u$, corresponds to the frequency at which the open-loop gain reaches 0 dB. The phase margin is determined from the phase response at this frequency as

\begin{equation}
PM = 180^\circ + \angle A_{\mathrm{OL}}(f_u),
\label{eq:phase_margin}
\end{equation}

where $A_{\mathrm{OL}}$ denotes the open-loop voltage gain.

\subsection{Common-Mode Rejection and Terminal Resistances}

The common-mode rejection ratio (CMRR) is determined using two separate AC simulations. A differential excitation is applied to obtain the differential-mode gain, while identical signals are applied to both input terminals to obtain the common-mode gain. The CMRR is expressed in decibels as

\begin{equation}
\mathrm{CMRR}_{\mathrm{dB}} =
20\log_{10}\left(
\frac{|A_{\mathrm{DM}}|}{|A_{\mathrm{CM}}|}
\right),
\label{eq:cmrr}
\end{equation}

where $A_{\mathrm{DM}}$ and $A_{\mathrm{CM}}$ represent the differential-mode and common-mode voltage gains, respectively.

The differential input resistance, common-mode input resistance, and output resistance are obtained through DC transfer function (.tf) analyses using the corresponding input excitation configurations.

\subsection{Transient Response and DC Characteristics}

The large-signal response is evaluated through transient simulation by applying a fast input pulse. The slew rate (SR) is extracted from the maximum slope of the output voltage during the transition, expressed as

\begin{equation}
\mathrm{SR} =
\max\left|\frac{dV_o}{dt}\right|.
\label{eq:slew_rate}
\end{equation}

Transient simulations are conducted with external load capacitances of 0, 50, 100, and 200 pF to evaluate the dependence of slew rate on the capacitive load.

The output voltage swing is determined through a DC sweep with the amplifier configured as a unity-gain buffer. The input voltage is varied across the supply range, and the positive and negative output voltage limits are extracted from the voltage transfer characteristic.

The input offset voltage is estimated from the DC output voltage of the unity-gain configuration when the non-inverting input is grounded.

\subsection{Power Consumption and Noise Analysis}

The quiescent supply current is extracted from the DC operating point analysis. For the positive supply rail, the corresponding power is given by

\begin{equation}
P_{+} = V_{DD}I_{DD},
\label{eq:positive_power}
\end{equation}

where $I_{DD}$ is the current drawn from the positive supply.

For a dual-supply configuration, the total quiescent power consumption is determined from the contributions of both supply rails.

Noise analysis is performed over a frequency range of 0.01 Hz to 1 kHz. The input-referred noise (IRN) is evaluated over selected frequency bands corresponding to EEG, ECG, and EMG signals. The integrated input-referred RMS noise is expressed as

\begin{equation}
v_{\mathrm{n,rms}} =
\sqrt{\int_{f_1}^{f_2} S_{\mathrm{v,in}}(f)\,df},
\label{eq:noise}
\end{equation}

where $S_{\mathrm{v,in}}(f)$ denotes the input-referred voltage noise power spectral density, and $f_1$ and $f_2$ represent the lower and upper frequency limits of the selected band.

\subsection{Temperature Dependence}

The temperature dependence of the amplifier is investigated at $-27^\circ$C, 0$^\circ$C, and 27$^\circ$C. The simulations examine variations in DC gain, phase margin, bandwidth, output resistance, CMRR, power consumption, output voltage swing, input offset voltage, and slew rate.

\section{RESULTS AND DISCUSSION}

\subsection{Open-Loop Gain, Bandwidth, and Stability}

\begin{figure}[!t]
\centering
\includegraphics[width=\columnwidth]{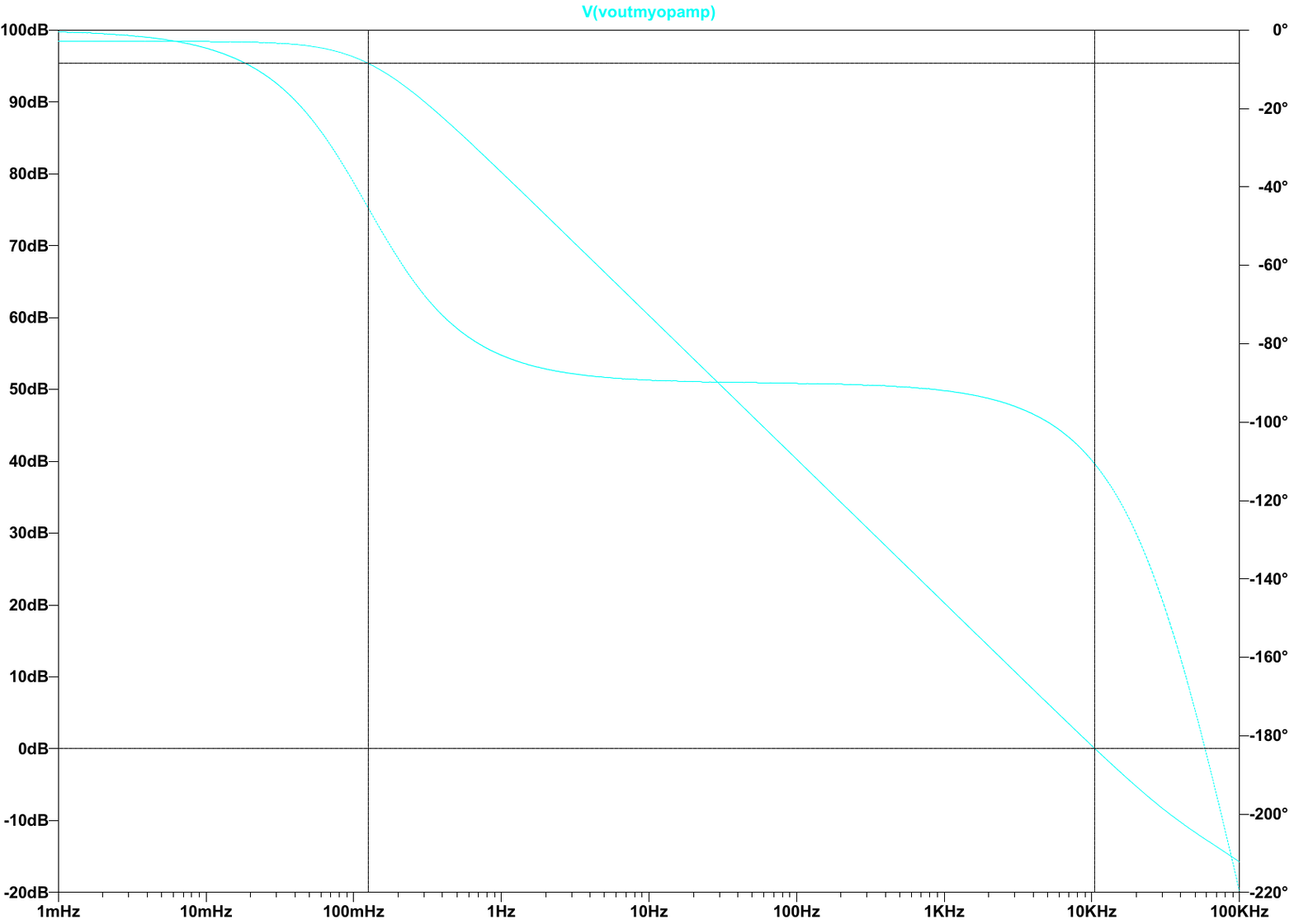}
\caption{Simulated open-loop magnitude and phase response at 27$^\circ$C with a 200 pF capacitive load.}
\label{fig:ac}
\end{figure}

The open-loop frequency response of the amplifier at 27$^\circ$C is presented in Fig.~\ref{fig:ac}. Under a capacitive load of 200 pF, the amplifier achieves a DC gain of 98.4 dB, an open-loop $-3$ dB bandwidth of 0.124 Hz, and a unity-gain bandwidth of 10.5 kHz. The high DC gain is obtained through the cascaded amplification stages and the selection of transistor dimensions in the differential and common-source stages.

The phase margin at the unity-gain frequency is 69.2$^\circ$, indicating adequate stability under the nominal simulation conditions. The frequency response reflects the combined effects of transistor sizing, bias current, load capacitance, and the Miller compensation network.

Although the amplifier achieves a high DC gain, its relatively limited unity-gain bandwidth restricts its operation at higher frequencies. This limitation is particularly relevant when selecting the closed-loop gain for biomedical signal conditioning, since the available closed-loop bandwidth depends on the feedback configuration.

\subsection{Input Resistance, Output Resistance, and Common-Mode Rejection}

The DC transfer function analysis yields an output resistance of 148 $\Omega$ at 27$^\circ$C. The relatively low output resistance is associated with the complementary output-stage configuration, which provides current drive to the capacitive load.

The differential-mode and common-mode input resistances obtained from the simulation are both approximately $1\times10^{20}$ $\Omega$. These values reflect the negligible gate current represented by the transistor models and should therefore be interpreted as model-dependent simulation results rather than experimentally attainable input resistances.

The common-mode gain is 1.21 V/V, resulting in a common-mode rejection ratio (CMRR) of 96.8 dB. This characteristic is desirable in differential signal acquisition, where common-mode interference must be suppressed while preserving the differential input signal.

\subsection{Transient Response and Load Dependence}

\begin{figure}[!t]
\centering
\includegraphics[width=\columnwidth]{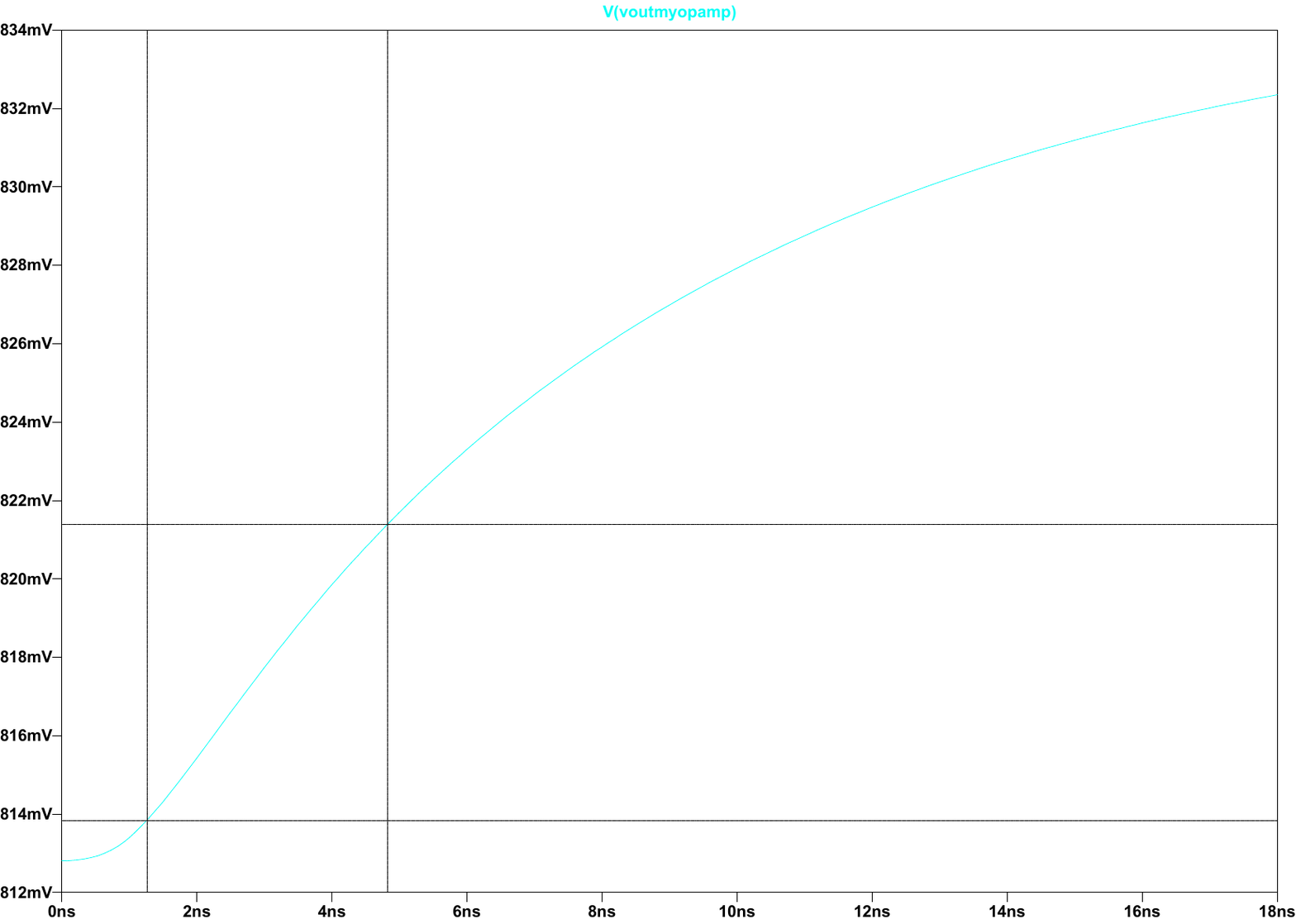}
\caption{Simulated output transition used to extract the slew rate with a 200 pF capacitive load.}
\label{fig:slew_rate}
\end{figure}

Fig.~\ref{fig:slew_rate} presents the simulated output transient response with a capacitive load of 200 pF. The slew rate extracted from the rising transition is approximately 2.11 V/$\mu$s.

The influence of load capacitance on the slew rate is evaluated using four different loading conditions, as summarized in Table~\ref{tab:slew_load}. Without an external load capacitor, the amplifier exhibits a slew rate of 50.3 V/$\mu$s. Increasing the load capacitance to 50, 100, and 200 pF reduces the slew rate to 6.36, 3.91, and 2.11 V/$\mu$s, respectively.

\begin{table}[!t]
\centering
\caption{Slew Rate Under Different Capacitive Loads}
\label{tab:slew_load}
\begin{tabular}{|c|c|}
\hline
\textbf{Load Capacitance (pF)} &
\textbf{Slew Rate (V/$\mu$s)} \\
\hline
0 & 50.3 \\
\hline
50 & 6.36 \\
\hline
100 & 3.91 \\
\hline
200 & 2.11 \\
\hline
\end{tabular}
\end{table}

The reduction in slew rate with increasing load capacitance reflects the greater charge required to vary the output voltage. These results illustrate the dependence of the large-signal response on the capacitive loading condition.

\subsection{Input Offset Voltage and Output Voltage Swing}

\begin{figure}[!t]
\centering
\includegraphics[width=\columnwidth]{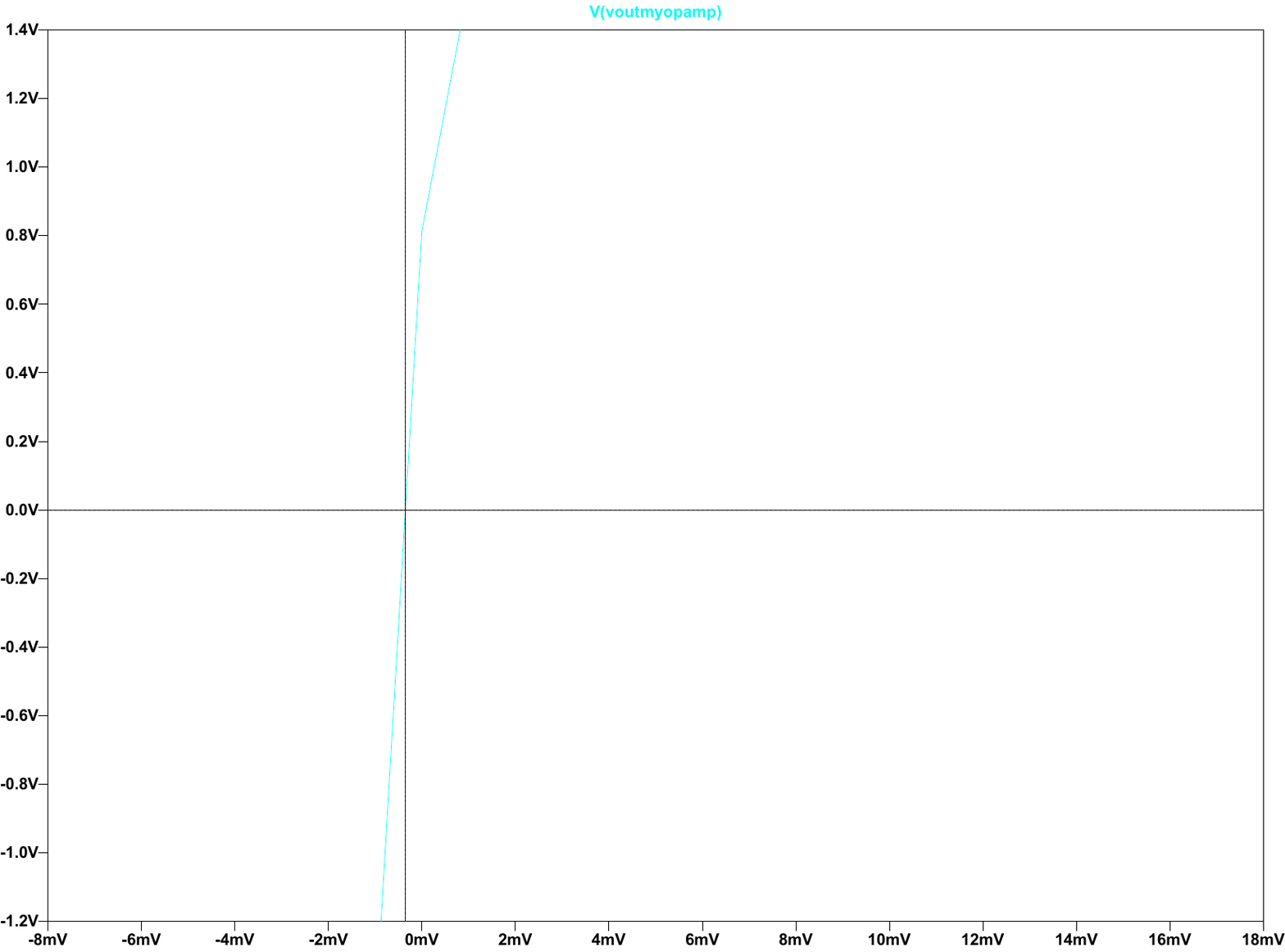}
\caption{Simulated DC voltage transfer characteristic near the input offset region.}
\label{fig:offset}
\end{figure}

The DC voltage transfer characteristic near the input offset region is shown in Fig.~\ref{fig:offset}. At 27$^\circ$C, the reported input offset voltage is approximately $-353$ $\mu$V.

The amplifier provides an output voltage range from $-1.53$ V to $+1.53$ V under supply voltages of $\pm$1.8 V. This corresponds to a total output swing of 3.06 V. The available output range is limited by the voltage headroom required by the output-stage transistors.

\subsection{Power Consumption and Transistor Area}

The DC operating point simulation indicates that the current drawn from the positive supply is approximately 0.33 mA. At a positive supply voltage of 1.8 V, the corresponding positive-rail power consumption is approximately 0.59 mW.

The combined transistor channel area obtained from the selected device dimensions is approximately 0.0065 mm$^2$. This value represents only the transistor channel area and does not account for passive components, interconnections, isolation structures, or other physical layout requirements.

\subsection{Input-Referred Noise}

The input-referred noise (IRN) is evaluated over selected frequency bands associated with EEG, ECG, and EMG signals. The integrated RMS noise values are summarized in Table~\ref{tab:biomed_noise}.

\begin{table}[!t]
\centering
\caption{Simulated Input-Referred Noise Over Selected Biomedical Frequency Bands}
\label{tab:biomed_noise}
\begin{tabular}{|c|c|c|}
\hline
\textbf{Signal} &
\textbf{Frequency Band (Hz)} &
\textbf{IRN ($\mu$V$_{\mathrm{rms}}$)} \\
\hline
EEG & 0.5--50 & 1.84 \\
\hline
ECG & 0.5--100 & 2.60 \\
\hline
EMG & 10--500 & 5.78 \\
\hline
\end{tabular}
\end{table}

The integrated input-referred noise is 1.84 $\mu$V$_{\mathrm{rms}}$ over the selected EEG frequency band and 2.60 $\mu$V$_{\mathrm{rms}}$ over the ECG frequency band. For the wider frequency interval considered for EMG, the integrated noise increases to 5.78 $\mu$V$_{\mathrm{rms}}$.

These results provide an initial assessment of the amplifier noise performance for biopotential signal conditioning. However, the suitability of the amplifier for a particular biomedical application also depends on signal amplitude, closed-loop gain, electrode characteristics, and system-level noise contributions.

\subsection{Temperature Dependence}

\begin{figure}[!t]
\centering
\includegraphics[width=\columnwidth]{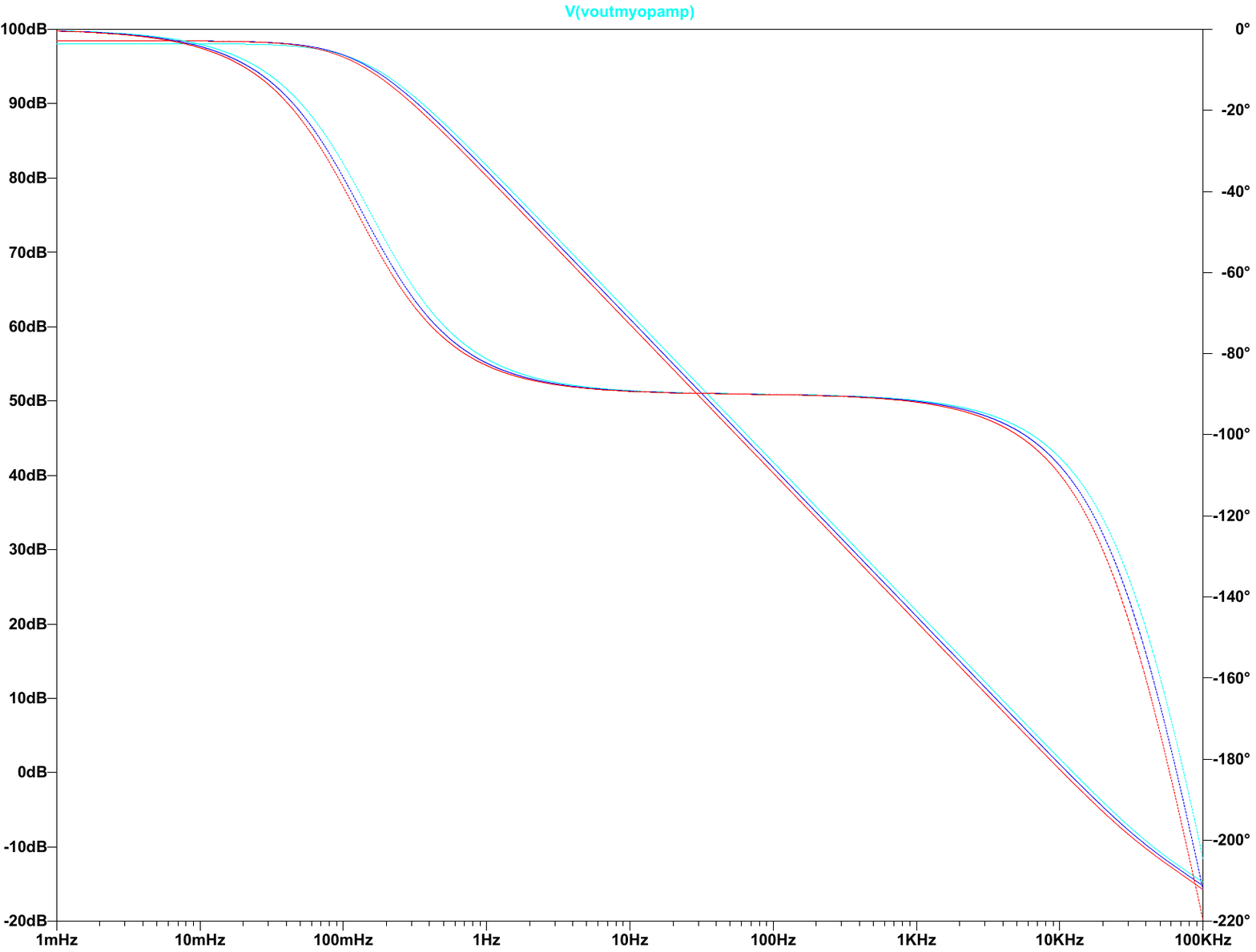}
\caption{Simulated open-loop magnitude and phase responses at $-27^\circ$C, 0$^\circ$C, and 27$^\circ$C.}
\label{fig:bode_temp}
\end{figure}

The frequency response and other performance parameters are evaluated at $-27^\circ$C, 0$^\circ$C, and 27$^\circ$C to investigate the temperature sensitivity of the amplifier. Fig.~\ref{fig:bode_temp} presents the open-loop frequency responses, while Table~\ref{tab:temp} summarizes the corresponding simulation results.

\begin{table}[!t]
\centering
\caption{Temperature Dependence of Amplifier Performance}
\label{tab:temp}
\begin{tabular}{|l|c|c|c|}
\hline
\textbf{Parameter} &
\textbf{$-27^\circ$C} &
\textbf{0$^\circ$C} &
\textbf{27$^\circ$C} \\
\hline
DC Gain (dB) & 98.07 & 98.43 & 98.40 \\
\hline
Phase Margin ($^\circ$) & 70.64 & 69.86 & 69.20 \\
\hline
UGB (kHz) & 12.45 & 11.46 & 10.50 \\
\hline
$-3$ dB BW (mHz) & 152.9 & 134.5 & 124.0 \\
\hline
Output Resistance ($\Omega$) & 300.7 & 199.2 & 148.0 \\
\hline
CMRR (dB) & 96.62 & 96.84 & 96.80 \\
\hline
$P_{+}$ (mW) & 0.363 & 0.464 & 0.590 \\
\hline
Negative Swing (V) & $-1.49$ & $-1.52$ & $-1.53$ \\
\hline
Positive Swing (V) & 1.48 & 1.50 & 1.53 \\
\hline
Offset ($\mu$V) & $-18.1$ & $-203.0$ & $-353.1$ \\
\hline
SR (V/$\mu$s) & 1.12 & 1.70 & 2.11 \\
\hline
\end{tabular}
\end{table}

The DC gain exhibits a relatively small variation across the evaluated temperature range, remaining between 98.07 and 98.43 dB. Similarly, the CMRR remains close to 97 dB, while the phase margin varies between 69.20$^\circ$ and 70.64$^\circ$.

The unity-gain bandwidth decreases from 12.45 kHz to 10.5 kHz as the temperature increases from $-27^\circ$C to 27$^\circ$C. In contrast, the slew rate increases from 1.12 to 2.11 V/$\mu$s, and the output resistance decreases from 300.7 to 148 $\Omega$. The positive-rail power consumption also increases with temperature, while the magnitude of the input offset voltage becomes larger.

The results indicate that the DC gain and common-mode rejection are relatively insensitive to temperature within the evaluated range, whereas the output resistance, slew rate, and power consumption exhibit greater temperature dependence.

\subsection{Behavioral Macromodel}

A simplified SPICE behavioral macromodel is developed using parameters extracted from the transistor-level simulations. The model represents the differential input, open-loop DC gain, dominant-pole response, output resistance, and output voltage limits of the amplifier.

\begin{verbatim}
* Behavioral op-amp macromodel
.subckt myOpamp_macro Vim Vip VDD Vo VSS

Rid Vip Vim 1e20
Ric1 Vim 0 1e20
Ric2 Vip 0 1e20

E1 Vo_mid 0 Vip Vim 1

R1 Vo_mid Vx 1
C1 Vx 0 1.283

B1 Vo_out 0 V=limit(83487.5*V(Vx),
+ -1.53,1.53)

Ro Vo Vo_out 148.142

Rbypass1 VDD 0 10Meg
Rbypass2 VSS 0 10Meg

.ends myOpamp_macro
\end{verbatim}

The macromodel is intended for preliminary system-level simulations in which the principal gain and output characteristics are required. It does not explicitly reproduce the transistor-level noise, slew-rate limitation, common-mode rejection, supply current, or temperature-dependent behavior of the amplifier.

\section{COMPARISON WITH PRIOR WORK}

Table~\ref{tab:sota} compares the amplifier with selected CMOS operational transconductance amplifiers reported in the literature. The comparison includes technology node, supply voltage, capacitive load, voltage gain, unity-gain bandwidth, and power consumption. Both simulation-based and experimentally characterized designs are included, with their evaluation methods identified separately.

\begin{table*}[!t]
\centering
\caption{Performance Comparison With Previously Reported CMOS Amplifiers}
\label{tab:sota}
\begin{tabular}{|l|c|c|c|c|c|c|}
\hline
\textbf{Parameter} &
\textbf{This Work} &
\cite{1} &
\cite{2} &
\cite{3} &
\cite{Kulej2020HighGain} &
\cite{8} \\
\hline
Technology (nm) & 180 & 180 & 65 & 180 & 180 & 130 \\
\hline
Evaluation & Sim. & Exp. & Exp. & Exp. & Exp. & Sim. \\
\hline
Supply Voltage (V) & $\pm1.8$ & 0.7 & 0.25 & 0.3 & 0.3 & $\pm0.15$ \\
\hline
Load Capacitance (pF) & 200 & 20 & 15 & 30 & 30 & 20 \\
\hline
Low-Frequency Gain (dB) & 98.4 & 57.5 & 70 & 64.7 & 98 & 42 \\
\hline
UGB (kHz) & 10.5 & 3000 & 9.5 & 2.96 & 3.1 & 160 \\
\hline
Total Power ($\mu$W) & -- & 25.4 & 0.026 & 0.0126 & 0.013 & 0.09 \\
\hline
\end{tabular}

\vspace{2mm}
\footnotesize{Sim.: simulation; Exp.: experimental characterization.
The positive-rail power consumption for this work is approximately
590 $\mu$W. The total dual-supply power remains to be verified.}
\end{table*}

The amplifier achieves a simulated DC gain of 98.4 dB under a capacitive load of 200 pF. Among the selected designs, Kulej and Khateb \cite{Kulej2020HighGain} reported a comparable DC gain of 98 dB using a bulk-driven architecture in the same CMOS technology node.

The present design is evaluated with a larger capacitive load than the other amplifiers included in the comparison. However, its unity-gain bandwidth remains substantially lower than that of several previously reported designs \cite{1,8}. Furthermore, its higher supply voltage and positive-rail power consumption indicate limitations in power efficiency relative to ultra-low-voltage architectures.

The comparison therefore highlights the trade-offs associated with the present architecture, particularly its high DC gain and capacitive load driving capability at the expense of bandwidth and power efficiency. Differences in supply voltage, circuit topology, loading conditions, and evaluation methods should be considered when interpreting the comparative results.

\section{CONCLUSION}

This paper presented the design and transistor-level simulation of a gate-driven three-stage operational amplifier using 180 nm CMOS predictive technology models. The architecture combines an NMOS differential input stage, a PMOS common-source gain stage with Miller compensation, and a complementary push-pull output stage. At 27$^\circ$C with a capacitive load of 200 pF, the amplifier achieves an open-loop DC gain of 98.4 dB, a phase margin of 69.2$^\circ$, a common-mode rejection ratio of 96.8 dB, and an output resistance of 148 $\Omega$. The simulated slew rate is 2.11 V/$\mu$s, with an output voltage swing of $\pm$1.53 V. The power drawn from the positive supply is approximately 0.59 mW.

The input-referred noise values of 1.84, 2.60, and 5.78 $\mu$V$_{\mathrm{rms}}$ over the selected EEG, ECG, and EMG frequency bands, respectively, indicate the potential of the amplifier for biomedical signal conditioning. Temperature-dependent simulations demonstrate relatively small variations in DC gain, phase margin, and common-mode rejection across the evaluated temperature range. However, the unity-gain bandwidth of 10.5 kHz remains a limitation, particularly for applications requiring higher closed-loop gains and wider signal bandwidths.

Future work will focus on optimizing the biasing and frequency compensation networks to improve bandwidth and power efficiency while maintaining voltage gain and stability. Further investigation through process variation analysis, post-layout simulations, and experimental characterization is necessary to establish the practical performance of the amplifier. The results presented in this study provide a basis for further development of CMOS analog front-end circuits for low-frequency biomedical instrumentation.

\section*{ACKNOWLEDGMENT}

The author thanks Dr. Aubrey Beal for providing the initial SPICE files and reference circuit. ChatGPT (OpenAI) was used to assist with manuscript organization, language refinement, and literature referencing. The author takes full responsibility for the technical content and final manuscript.

\end{document}